# Human–AI Agents Collaboration on a Long-Standing Open Problem in Mechanics: Skew-Slab Collapse

M.Z. Naser, PhD, PE
School of Civil and Environmental Engineering & Earth Sciences, Clemson University, USA
Artificial Intelligence Research Institute for Science and Engineering, Clemson University, USA
E-mail: mznaser@clemson.edu, Website: www.mznaser.com

## Abstract

The collapse load of skew (rhombic) slabs under the square yield criterion has remained an open problem since Mansfield's kinematic treatments of the 1950s. The available literature spans several decades, yet it either reports upper bounds alone or evaluates them numerically, and does not address the unilateral corner condition under which an unanchored slab separates from its supports at the acute corners. This paper establishes what are, to the author's knowledge, the first two-sided brackets for this problem through a human–AI (artificial intelligence) agents collaboration in which the agents propose candidate mechanisms and equilibrium fields, while a symbolic verifier evaluates them in exact rational and algebraic arithmetic. Our analysis derives exact brackets at eight skew angles between 90° and 28.07°, chosen to keep the geometry rational, with bracket ratios ranging from 1.365 to 1.517. We report that the corner-lever correction to the yield-line load increases monotonically across the eight certified angles, from 8.2% at 90° to 21.6% at 28.07°. This certified correction exceeds the traditional 10% design allowance for $\theta \leq 67.38°$, and reaches roughly twice that allowance at strong skew. Thus, published design coefficients that omit corner effects appear to underestimate the required moment capacity by at least 8.1% at zero skew, with larger deficits at greater skew. These findings demonstrate that human–AI agent computation can produce checkable two-sided brackets for long-standing open problems in structural mechanics. Finally, we share a simple design aid to facilitate the evaluation of skewed slabs.

*Keywords*: Mechanics, Slabs, Collapse, AI agents, Large language models.

## 1.0 Introduction

Yield-line analysis, introduced by Johansen [1,2], evaluates kinematically admissible trial mechanisms and hence provides an upper bound on the collapse load [3,4]. Because that bound alone cannot confirm safety, a statically admissible equilibrium moment field is needed to supply the complementary lower bound and bracket the true capacity from both sides [5,6]. For rectangular slabs, this bracket is classical because Hillerborg's [7] strip fields certify the lower bound, and diagonal yield-line mechanisms certify the upper bound. In the simplest cases, the two coincide, so the collapse load is known.

For skew (rhombic) slabs, the situation is qualitatively different, as the literature, which spans from Mansfield's [8] treatment of the square yield diagram to the modern automated methods, is almost entirely one-sided, floating-point (i.e., numerical), or both. Skew slab geometries arise routinely in civil infrastructure (e.g., reinforced concrete (RC) floor plates framed on skewed grids). In practice, corner levers and fans are often omitted and covered by a 10% safety margin recommended in design guidance, as noted in Kennedy and Goodchild [9]. Automated analyses of other slab geometries have found discrepancies ranging from 11.3% to 39.66%, which demonstrates that the often adopted 10% safety margin is not universally conservative [9,10]. In one study, Kumar et al. [11] derive design tables from a finite set of preassigned yield-line patterns without explicit corner-fan or corner-lever variables, compare their coefficients with codal values at zero skew, but report no independent static lower-bound certification at strong skew. Thus, a question often arises: if the corner correction grows with skew (as the geometry of the acute corner suggests), the uniform 10% convention may substantially underestimate the required moment capacity in slabs where skew is pronounced. Prior work provides analytical square-criterion results for rhombic plates and numerical limit-analysis estimates under the boundary conditions considered in those studies [12–14]. However, we were unable to find a published exact kinematic–static certificate for the unilateral, nonanchored corner-lift-off problem considered in this study.

Three compounding difficulties explain why the skew-slab collapse bracket has resisted solution, and they revolve around how manual computation, however careful, cannot easily overcome. First, although any kinematically admissible mechanism supplies an upper bound, identifying the critical mechanism—or the least upper bound within a prescribed mechanism family—requires optimization over mechanism topology and geometry [15]. Second, certifying an equilibrium moment field requires proving that the yield criterion is satisfied throughout the slab (i.e., a global admissibility statement that naive (i.e., finite-checkpoint) sampling cannot establish [6]). Instead, it requires a domain-wide certificate, obtained via exact symbolic extremization. Third, global certification of polynomial inequalities over a skew polygon can be formulated as a real quantifier elimination problem. Indeed, complete procedures exist, but their worst-case complexity is doubly exponential in the number of variables [16]. These analytic barriers are amplified by the combinatorial richness of the mechanism family itself, since corner fans, corner-pivot levers, roof variants, and their mutual exclusions define a large search space, particularly under the realistic unilateral (lift-off) corner condition that Mansfield's [12] simply supported family does not treat.

The above, when coupled with recent demonstrations that artificial intelligence (AI) agents can resolve open problems in mathematics, suggests that a similar architecture may transfer productively to open problems in structural mechanics [17,18]. Herein, the kinematic–static duality of limit analysis provides a natural separation between candidate generation (approximate search over mechanism geometries and field coefficients) and formal certification (exact symbolic verification of admissibility and bound validity). This paper reports such a transfer, carried out through a human–AI agent collaboration in which the agents propose candidate mechanisms and equilibrium-field coefficients. At the same time, a symbolic verifier certifies them in exact rational and algebraic arithmetic to produce two-sided collapse brackets for simply supported skew slabs across a range of skew angles under the square yield criterion, with realistic corner lift-off.

The resulting brackets demonstrate that the corner-lever correction to the classical yield-line load increases monotonically across the eight certified angles and is certified to exceed the traditional design allowance from 67.38° onward. This means that currently published design-coefficient tables for skew slabs may prove unconservative for slabs with genuine corner lift-off (unilateral supports); slabs whose corners are held down are not covered by this comparison, by margins that substantially exceed the allowance at strong skew. Our verification process itself yields methodological findings on the reliability of symbolic computation for certification, which bear directly on the trustworthiness of AI-agent-assisted computation. Therefore, the mechanics and the methodology are inseparable in this effort, since neither the breadth of search that the agent provides nor the certification rigor that exact arithmetic demands could have been achieved by the human analyst or the AI agent working alone.

## 2.0 Related work

This section reviews prior art on collapse bounds for skewed slabs and on AI-assisted resolution of open scientific problems (since, to our knowledge, none has been applied to the field of structural mechanics).

### *2.1 Collapse bounds for skew slabs*

A rigorous collapse assessment of a rigid, perfectly plastic plate requires the two limit-analysis theorems to be distinguished. The first is a kinematically admissible velocity field or yield-line mechanism that provides an upper bound on the collapse load. Then, the second is a statically admissible bending-moment field that satisfies equilibrium, the boundary conditions, and the yield inequality throughout the plate, and provides a lower bound. Fundamentally, both constructions refer to the same geometry, loading, support, or contact conditions, and yield criterion. Therefore, coincidence of the bounds determines the exact collapse load; otherwise, they define a certified interval that contains it [15,19].

Mansfield's [8] early work under the square yield criterion was explicitly kinematic, in which he described his method as an upper-bound method and stated that some of the mechanisms considered were "*believed*" to be exact. Mansfield [12] subsequently provided the principal analytical reference for uniformly loaded rhombic plates that satisfy the square yield criterion, and the resulting collapse-pressure curves have been used as benchmarks in subsequent numerical studies [13,14]. However, Mansfield [12] does not present a statically admissible moment field paired with a kinematic construction for the same square-criterion problem, and the support model does not explicitly formulate unilateral corner contact, under which separation is permitted, and no tensile hold-down reaction is available.

This distinction does not imply that exact plate solutions are unknown in general. Fox [20] constructed an exact square-criterion solution for a uniformly loaded clamped square plate and extended the construction to clamped plates of regular polygonal shape. Fox's solution demonstrates how a kinematic mechanism and a statically admissible field can establish exactness. However, the clamped boundary condition and regular-polygon geometry are different from those of a simply supported rhombus. Thus, this solution does not address the skew-slab gap considered here.

Later computational investigations improved the available numerical estimates, as shown in the work of Capsoni and Vicente da Silva [13] (who analyzed simply supported and clamped rhombic plates using a kinematic Mindlin-plate finite element (FE) model governed by the von Mises criterion). In comparing their results with Mansfield's square-criterion solution, they called the original Mansfield curve a "*lower bound*" and the curve obtained by multiplying it by $(2/\sqrt{3})$ an "*upper bound*." Their explanation makes clear that these labels arise from the relationship between the square and von Mises yield surfaces. In a way, these are cross-criterion comparison bounds, rather than a statically admissible field and a kinematically admissible mechanism for one square-criterion boundary-value problem. Other researchers [14,21] likewise produced numerical kinematic estimates for von Mises plates, including rhombic cases. One example can be seen in the work of Nguyen-Xuan et al. [14], who noted that numerical quadrature "*cannot be said that the formulation yields a strict upper bound using this formula.*"

Along the way, paired computational procedures have also been developed. Le et al. [19] formulated FE upper- and lower-bound methods for plates governed by the von Mises criterion. Their benchmark set did not include the square-criterion rhombic problem, and they acknowledged that "*solutions obtained in the static problems are approximations of lower-bound due to criterion of the mean was used.*" While discontinuity layout optimization provides a systematic means of identifying complex yield-line patterns under a piecewise-linear yield criterion [15], it remains a numerical kinematic method unless an independently admissible moment field accompanies its result. These methods demonstrate the computational feasibility of bound optimization, but they do not provide the required exact static–kinematic bracket for the problem at hand.

On a parallel front, design-oriented studies address a related but different objective. For example, Harrop [22] applied the strip method to skew slabs and derived an affinity relation for generating skew-slab designs from rectangular-slab designs. This was followed by Bhatt et al. [23], who developed and experimentally examined a direct-design procedure for RC skewed slabs; the authors explicitly described the procedure as "*leading in practice, to a lower bound*" on collapse. These studies are valuable for reinforcement proportioning, but did not seem to combine their design field or mechanism with an independently admissible construction on the opposite side of the bound for the same idealized square-criterion rhombic plate.

In the same vein, a related design convention is worth highlighting here since it requires careful interpretation. Kennedy and Goodchild [9] and Gilbert et al. [15] reported that an industry guide recommended a 10% margin because manual yield-line analysis might fail to identify the critical mechanism. They noted that the basis for that value was unclear. This is a pragmatic allowance for uncertainty in mechanism selection; it is not a certified corner correction and should not be presented as a skew-angle-dependent law.

## *2.2 AI agents for open problems*

The application of AI agents to long-standing open problems has advanced rapidly in mathematics, where propose-verify architectures pair approximate search (e.g., reinforcement learning or large language model (LLM)-guided exploration) with formal verification via symbolic proof assistants to produce machine-checkable derivations [17,18]. On this front, recent work demonstrates two related but distinct propose–check architectures. On the one hand, FunSearch [17] couples LLM-guided evolutionary program search to a deterministic evaluator and produced improved constructions for the cap-set problem, but it neither uses a formal proof assistant nor resolves the cap-set problem in full. On the other hand, AlphaProof instead uses reinforcement learning in the Lean [24] proof environment to make completed proofs kernel-checkable. This was noted at the 2024 International Mathematical Olympiad, where the system solved three of the five non-geometry problems and, together with AlphaGeometry 2 [25], achieved silver-medal-level performance [18].

Simply put, the pattern across these demonstrations encompasses a search component that explores a combinatorially large candidate space that no human analyst would exhaust manually, while the verification component ensures that every claimed result satisfies a formal criterion whose validity does not depend on the search process that generated the candidate. It is worth stressing that this separation between search and certification is both convenient and essential, since the search layer is permitted and expected to produce incorrect candidates at high rates. Thus, the overall reliability of the system rests on the soundness/completeness of the verification layer. One can imagine that any domain in which candidates are cheap to propose and expensive to certify — and in which certification is formal enough to be mechanized — would be a natural target for the same architecture. This observation motivates the present work.

To date, the author is unaware of an analogous demonstration in structural mechanics, even though several classical open problems in limit analysis share the propose-verify structure that has proven productive in mathematics. So, the fact that the kinematic–static duality provides exactly the separation that the architecture requires (i.e., mechanisms are candidates whose evaluation yields upper bounds, equilibrium fields are certificates whose admissibility yields lower bounds, and the two meet only at the true collapse load, which is the open unknown). More specifically, the mechanism side of this problem is amenable to numerical search over continuous geometric parameters. In contrast, the equilibrium side demands exact computation that tolerates no approximation, a division that maps directly onto the propose-verify workflow.

## 3.0 The human–AI agent computational framework

The human–AI agent computational framework rests on four principles: First, the exact verifier is built and tested against known analytical solutions before any search begins. This means that its correctness does not depend on the search process it will later judge. Second, numerical optimization proposes candidates at random and is expected to produce incorrect or suboptimal ones at high rates. At the same time, the exact layer re-derives each candidate in exact rational or algebraic arithmetic (i.e., nothing the search layer produces is treated as a result until the exact layer has accepted it). Third, every value reported in the certified family bracket is an exact certificate — a rational fraction for upper bounds, an algebraic value for lower bounds — not a numerical approximation; comparison values drawn from the search layer are labeled as numerical. Fourth, the verification layer rejects any result it cannot fully verify, so that an incomplete symbolic solve or an undecidable evaluation halts the pipeline instead of passing an unverified value through (see Fig. 1).

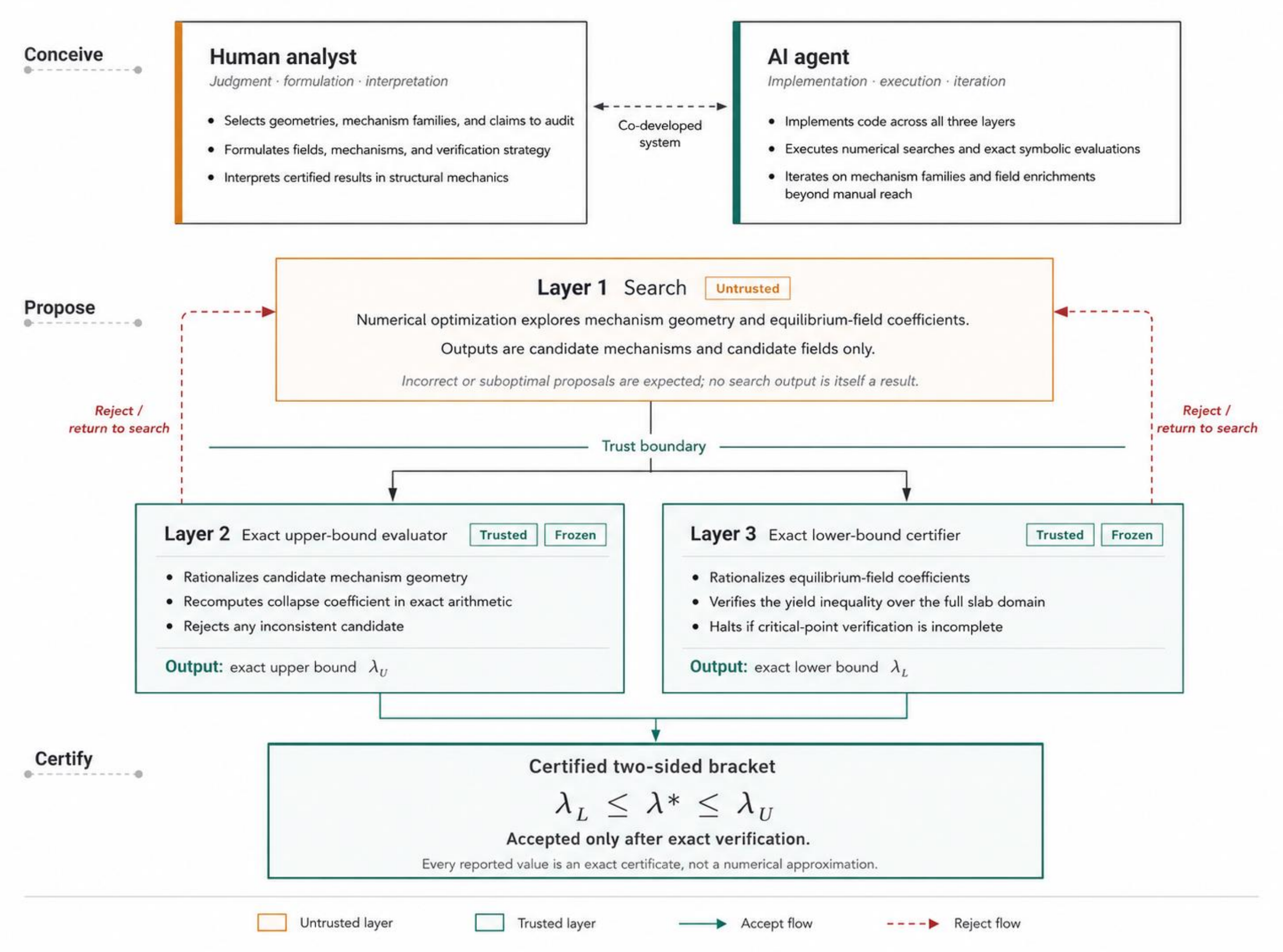

Fig. 1 Illustration of the proposed framework

The framework is implemented as three strictly separated computational layers, each with a defined trust level. The search layer (untrusted) consists of numerical optimizers that explore the mechanism parameter space and a linear program that minimizes the peak moment over the equilibrium-field coefficients. The exact upper-bound evaluator (trusted, frozen behind controls) takes a rationalized mechanism geometry from the search layer and computes the collapse coefficient as an exact rational fraction. In the event of any inconsistency in the underlying linear system, the candidate is rejected. The exact lower-bound certifier (trusted) takes a rationalized coefficient vector for an equilibrium moment field and verifies that the yield criterion is satisfied at every point of the domain by enumerating all critical points of each moment component in exact arithmetic. Thus, any incompleteness in this enumeration halts the pipeline. The separation is enforced at the trust boundary such that the trusted evaluators do not consume search-layer numerics, and each rationalized candidate is re-derived from scratch in exact arithmetic before it is accepted. Both exact layers are tested against known closed-form solutions before use, including a negative control that must reject a known inadmissible field.

The division of labor between the human and an AI agent reflects the asymmetry between judgment and computation that defines their collaboration. The human analyst determines the research direction (which geometries to study, which mechanism families to explore, which prior-art claims to audit), formulates the mathematical structure of the fields and mechanisms, designs the exact verification strategy, and interprets the results in the language of structural mechanics. The AI agent implements the code across all three layers, executes searches and exact evaluations, identifies and repairs potential syntax issues in the verification pipeline, and iterates on mechanism families and field enrichments at a pace that enables systematic exploration of the parameter space.

This means that neither party's contribution is reducible to a service role, since the human analyst could not have explored the mechanism and field spaces at the breadth and speed the agent provides, and the agent could not have formulated the verification strategy or recognized the engineering significance of the results without the human's domain knowledge. Therefore, the framework is not a post-hoc application of an AI tool to a finished methodology but a co-developed system in which the exact verification layer ensures that the final results are independent of the trustworthiness of either party's exploratory work.

Each cycle of the propose–verify loop follows this sequence, in which the search layer runs a multistart numerical optimization over the mechanism parameters or solves the peak-moment linear program over the field coefficients, and returns a floating-point candidate. That candidate is then rationalized to nearby small-denominator rationals, which converts an approximate optimum into an exact object that the trusted layers can evaluate. The rationalized object is re-derived from scratch, so that the exact upper-bound evaluator resolves the compatibility system and recomputes the collapse coefficient, $k$, as a rational fraction between the internal plastic dissipation and the external work per unit load without reference to the search value, while the exact lower-bound certifier enumerates the critical points of each moment component, tests the algebraic form of Nielsen and Hoang [5] inequalities, and applies the reaction gate (to be detailed in Section 6.5). Thus, a candidate that survives is reported as a bracket, and a candidate that fails returns to the search layer with the failing constraint identified, which is the only information permitted to cross the trust boundary in that direction. Rationalization is carefully lossy, so a rationalized candidate is generally slightly worse than its floating-point parent, and the reported bracket is the exact value of the rationalized mechanism rather than the optimum the search located.

It is worth specifying that two commonly accessible frontier model agents were used in this study. Anthropic's Fable 5 (effort set at extra high) served as the primary agent, and OpenAI's GPT 5.6 Sol (effort set at extra high) served as an independent second reviewer of the primary agent's output, alongside the human analyst. The search phase required approximately four hours, and the verification phase a further eight hours, and all work was carried out using the Claude Code and Codex desktop applications on standard monthly subscriptions (without dedicated API access or privileged model versions). Therefore, the computational barrier to reproducing or extending this work is low, and could be more affordable if open-weight models are used. Since the trusted layers re-derive every candidate from scratch using Python and reject whatever they cannot verify, changing the model or effort setting alters the rate at which admissible candidates are found without changing which candidates are admissible. What the agent supplies is search throughput, and what the framework ensures is that throughput is never converted into an unverified result. Optimizing the framework for other models and problems beyond the present one is the subject of ongoing work and lies outside the scope of this study.

# 4.0 Problem statement and notation

This section presents the problem statement and related notation. More specifically, this section defines the rhombus geometry, yield criterion, normalization, support conditions, and the eight-angle family.

## *4.1 Geometry, criterion, load*

Consider a rhombus of unit side with corners (see Fig. 2):

$A = (0,0), B = (1,0), C = (1 + c, s), D = (c, s)$, where $(c, s) = (cos\theta, sin\theta)$ and $\theta$ is the acute angle at $A$ and $C$ (the obtuse angle $\pi - \theta$ sits at $B$ and $D$), with the center at $G = ((1 + c)/2, s/2)$. All four edges are simply supported. The slab is isotropically reinforced and obeys the square (Johansen) yield criterion. So, for every direction $n = (n_x, n_\gamma), |n| = 1$, the normal bending moment:

$$m_\mathrm{n} = m_\mathrm{xx} {n_\mathrm{x}}^2 + 2 m_{\mathrm{x}\gamma} n_\mathrm{x} n_\gamma + m_{\gamma\gamma} {n_\gamma}^2 \tag{1}$$

must satisfy $-m' \leq m_\mathrm{n} \leq m$, where $m$ is the sagging capacity and $m'$ the hogging capacity; $m' = m$ except where noted. The load $w$ is uniform, and results are reported through the dimensionless collapse coefficient:

$$k = wL^2/m, L = 1 \ (side \ length) \tag{2}$$

Mansfield normalizes on a rhombus on the inscribed-circle radius $a = ½\ell \ sin\theta$ (his Eq. 2; $\ell$ = side length) and reports $pa^2/M$; the conversion is:

$$pa^2/M = ksin^2\theta/4, with \ k = 4(pa^2/M)/sin^2\theta \tag{3}$$

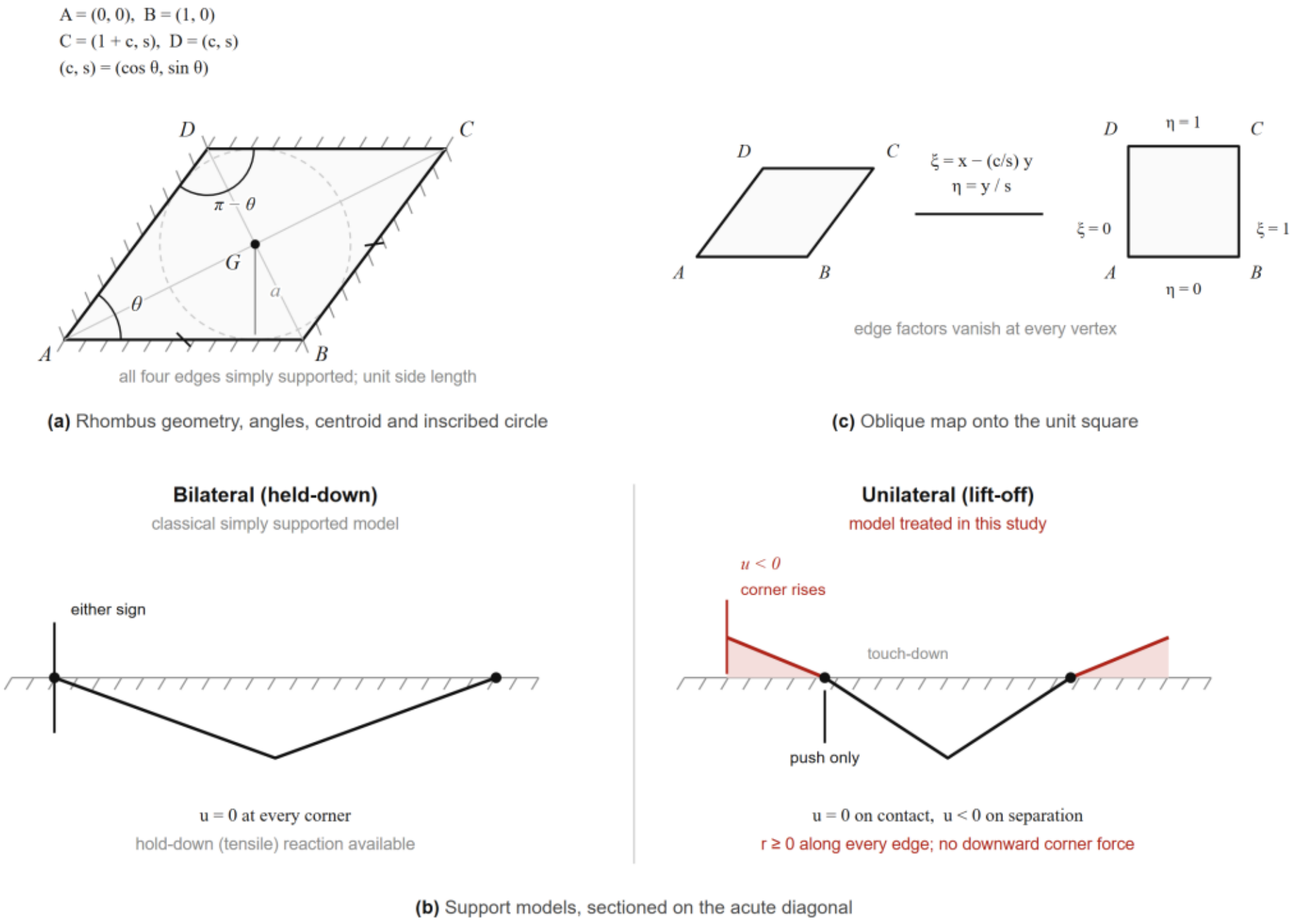

Fig. 2 Illustration of skewed slab

### *4.2 Support conditions*

Two support models are distinguished herein. In the bilateral simply supported model, $u = 0$ is enforced on all edges, and the corners are held down. Then, in the unilateral (lift-off) model, the supports cannot pull down because corner regions may rise, and the constraint $u = 0$ is not enforced where the slab separates from the support. The unilateral condition is the realistic one for unanchored slabs. Of the mechanisms reported in Section 5, the corner-lever family lifts at the acute corners and is admissible only for the unilateral problem, while the fan mechanism has $u \geq 0$ everywhere and is admissible for both conditions; every bilateral mechanism is automatically a unilateral witness, since $u = 0$ on the supports satisfies the nonpenetration constraint.

It can be inferred that the two support models differ statically as well as kinematically. This is because a bilateral support may supply boundary reactions of either sign (including tensile hold-down along the edges and at the corners), while a unilateral support can only push. Thus, a statically admissible field for the lift-off problem must therefore produce a one-signed (compressive) Kirchhoff edge reaction and no downward corner force[1]. Kinematically, the unilateral constraint is the nonpenetration inequality $u \leq 0$ on the supported boundary ($u$ positive downward), with $u = 0$ where contact persists and $u < 0$ where the slab separates.

### *4.3 The eight-angle family*

This investigation covers eight skew angles, and each is labeled by its rational point $(c, s)$ on the unit circle. These comprise of 90° (validation control), 73.74° = (7/25, 24/25), 71.08° = (12/37, 35/37), 67.38° = (5/13, 12/13), 53.13° = (3/5, 4/5), 46.40° = (20/29, 21/29), 36.87° = (4/5, 3/5), and 28.07° = (15/17, 8/17). Choosing $(c, s)$ from Pythagorean triples keeps every vertex, mechanism and moment field in $\mathbb{Q}$, so both sides of the bracket can be certified in exact rational (or algebraic) arithmetic. In a way, the 73.74° and 71.08° cases narrow the 10% crossing to [71.08°, 67.38° ], while 46.40° fills the gap within 36.87° and 53.13°.

## **5.0 Upper bounds: exact mechanisms**

The mechanisms reported below are produced through the propose-verify cycle of Section 3, wherein the search layer explores mechanism parameter spaces, and each candidate geometry is then rationalized to nearby small-denominator rationals and re-derived through the exact upper-bound evaluator (i.e., the second layer of the framework).

### *5.1 Piecewise-affine mechanisms and exact evaluation*

A collapse mechanism is a piecewise-affine deflection field $u$ (positive downward) on an exact polygonal partition $\Omega_i$ of the rhombus: on each region, $u_i(x, y) = a_i + b_i x + c_i y$. The compatible field is solved from connectivity by noting how the unknowns are the $3N$ plane coefficients, and the equations are (i) $u = 0$ at two distinct points of every supported edge stub (hence on its whole line), (ii) continuity of the two adjacent planes at both endpoints of every hinge segment (hence along the whole hinge line), and (iii) one normalization, $u(G) = 1$. The (overdetermined, consistent) linear system is solved in exact arithmetic, with any inconsistency causing the mechanism to reject.

[1] This condition is formalized in Section 6.1 and certified in Section 6.5.

By the upper-bound theorem, for any admissible mechanism, the collapse load is:

$$w_c \leq D/E, E = \int_{\Omega} u dA = \Sigma_{\mathrm{i}} A_{\mathrm{i}} u_{\mathrm{i}}(\bar{x}_{\mathrm{i}}, \bar{y}_{\mathrm{i}}) \tag{4}$$

where $D$ is the plastic dissipation per unit load factor, $A_{\mathrm{i}}$ and $(\bar{x}_{\mathrm{i}}, \bar{y}_{\mathrm{i}})$ are the exact (shoelace) area and centroid of region $i$, and the centroid formula for $E$ (the external work per unit load) is exact because $u_i$ is affine. The dissipation reduces to a radical-free expression:

<u>Lemma (hinge dissipation identity).</u> Let adjacent regions $\Omega_{\mathrm{i}}, \Omega_{\mathrm{j}}$ share the hinge segment from $P_1$ to $P_2$, with $(\Delta_x, \Delta_y) = P_2 - P_1$, and let $(\Delta_b, \Delta_c) = (b_{\mathrm{j}} - b_{\mathrm{i}}, c_{\mathrm{j}} - c_{\mathrm{i}})$ be the gradient jump. Under the square criterion, the dissipation of the hinge is

$$D_{\mathrm{h}} = m^* |\Delta_c \Delta_x - \Delta_b \Delta_y| \tag{5}$$

where $m^* = m$ for a sagging fold and $m^* = m'$ for a hogging fold.

*Proof.* Continuity of $u$ at $P_1$ and $P_2$ makes the jump $\delta = u_{\mathrm{j}} - u_{\mathrm{i}}$ vanish at two points of the hinge line, hence along the line; so the gradient jump $\Delta g = (\Delta_b, \Delta_c)$ is purely normal: $\Delta_g \cdot t = 0$ for the tangent $t$. The relative rotation of the two plates about the hinge axis is the jump in normal slope, $\vartheta_{\mathrm{n}} = \Delta_g \cdot n$. For the square criterion, the dissipation per unit length of a yield line depends only on the normal moment capacity [1,5], so $D_{\mathrm{h}} = m^* |\vartheta_{\mathrm{n}}| \ell$ with $\ell = |P_2 - P_1|$. Since $n\ell = (\Delta_x, \Delta_y)$ (up to sign, absorbed by the absolute value), $D_{\mathrm{h}} = m^* |\Delta_g \cdot \Delta_x, \Delta_y| = m^* |\Delta_b \Delta_y - \Delta_c \Delta_x|$. The dissipation identity uses raw hinge vectors — no lengths/normalizations/radicals. This is the engine's methodological core:

<u>Proposition (rationality).</u> If all partition vertices, and hence all plane coefficients, are rational, then $E$, $D$, and the mechanism coefficient $k = D/E$ are exactly rational.

Fold signs (sagging vs. hogging) are read from the solved field (not pre-assigned). So, the dissipation is accumulated as $D = mS + m'H$ with $S$ and $H$ the sagging and hogging rotation sums. Admissibility gates, all exact over $\mathbb{Q}$. The region areas partition the rhombus area exactly (each deployed partition is certified as an explicit polygonal complex, with coverage, overlap, and hinge-completeness checked exactly before its bracket is reported); hinge-line continuity holds; sign and orientation conditions hold; and $E > 0$.

### 5.2 Corner-pivot levers with lift-off (90°–36.87°)

The lever family is built on the diagonal-X base (identified as the best base by exact comparison against the tested ridge alternatives and by multistart search at every angle, a search-layer observation (i.e., not a certificate)). Here, four yield lines from the center $G$ to the four corners. Each corner $V$ is then cut off by a lift-off "corner pivot" (cf. Park and Gamble [26]): the corner keeps a small quadrilateral element that pivots about the chord between two touch-down points on the adjacent edges, and the corner itself rises.

By the point symmetry of the rhombus, the two acute corners $A$, $C$ share one lever $(p_{\mathrm{a}}, f_{\mathrm{a}})$ and the two obtuse corners $B$, $D$ share another $(p_b, f_b)$; each lever is symmetric about its own diagonal.

The four degrees of freedom are: $p \in (0,1)$, the distance from the corner to its two touch-down points $T_1$, $T_2$ along the adjacent (unit-length) edges; and $f \in (0,1)$, the position of the fork point

$$F_V = V + f(G - V) \tag{6}$$

along the corner diagonally. The partition consists of four pentagonal edge regions (each supported on the edge stub between two neighboring corners' touch-downs and reaching $G$), and four unsupported corner elements $[V, T_1, F_V, T_2]$. The hinge set: the four diagonal segments $G - F_V$ (pentagon | pentagon), and the eight fork branches $F_V - T$ (pentagon | corner element); the chord $T_1$–$T_2$ is the pivot axis of the corner element. It is worth noting that the $m'$-independence is a validity statement and not a tightness statement. This is because any bilateral mechanism is also a unilateral mechanism, and as such, at small $m'$ the operative unilateral bracket is inherited from the bilateral fan ladder (as will be shown in Section 7.5).

<u>Lemma (fixed pentagons).</u> The four pentagon planes are independent of $(p_a, f_a, p_b, f_b)$: in the oblique coordinates $\xi = x - (c/s)y, \eta = y/s$ of Section 6, they are:

$$u_A B = 2\eta, u_B C = 2(1 - \xi), u_C D = 2(1 - \eta), u_D A = 2\xi \tag{7}$$

There are exactly the planes of the no-lever diagonal-X mechanism. Consequently, the lever degrees of freedom act only through the partition geometry and the corner-element planes.

*Proof.* Each pentagon's plane vanishes at two points on its support edge; hence, on the entire edge line. Continuity at both endpoints of each hinge $G - F_V$ propagates the normalization $u(G) = 1$ to all four pentagons. An affine function that vanishes on an edge line and equals $1$ at $G$ is unique, yielding the result. In particular, at the fork point of corner $V$ the (common) pentagon value is $u(F_V) = f_V$. The corner-element plane is then pinned by $u(T_1) = u(T_2) = 0$ and $u(F_V) = f_V$, and the corner deflection $u(V)$ is computed exactly; lift-off means $u(V) < 0$ (the corner rises). At every mechanism below, both acute corners lift, and the obtuse levers optimize nearly off. The solved fields are all-sagging: $H = 0$ exactly, so the mechanisms are valid for any hogging capacity $m' \geq 0$ (they are $m'$-independent).

For a trial geometry, the mechanism coefficient is

$$k(\theta; p_a, f_a, p_b, f_b) = (S + \rho H)/V_E, \rho = m'/m, \tag{8}$$

with $V_E$ as the swept volume (= $E$ above) and, at the mechanisms, $H = 0$. The critical geometry is the one that minimizes $k$ over the four lever parameters, which is equivalent to maximizing the moment capacity required at a fixed load. The search proceeds in two stages, with a numerical multistart minimization locating the search's best-found basin and a small-denominator rational geometry near that optimum, then re-derived exactly through the evaluator of Section 5.1. The rationality proposition guarantees that this re-derivation returns an exact fraction, and the resulting value of $k$ is the upper bracket. Given that any kinematically admissible mechanism bounds the collapse load from above, that value stands whether or not the search reached the true minimum, so no optimality claim attaches to it.

For the square control at $\theta = 90°$, the mechanism gives $k = 4{,}100{,}000/184{,}803 = 22.18579\ldots$, strictly below Mansfield's free-corner square value $pa^2/M = (4/3)(\sqrt{10} + 1) \approx 5.5497$, i.e., $k \approx 22.1988$ on his own problem [8]. Thus, the fork-distance family beats his radial-hinge family. The mechanism geometry of record at 53.13° is $(p_a, f_a, p_b, f_b)$ = (6/25, 39/50, 3/50, 47/50), giving $k = 169{,}250{,}000/5{,}123{,}191 = 33.03605\ldots$. The exact lever brackets are listed in Tables 1 and 2. The two mechanism families are drawn from their exact mechanisms in Fig. 3.

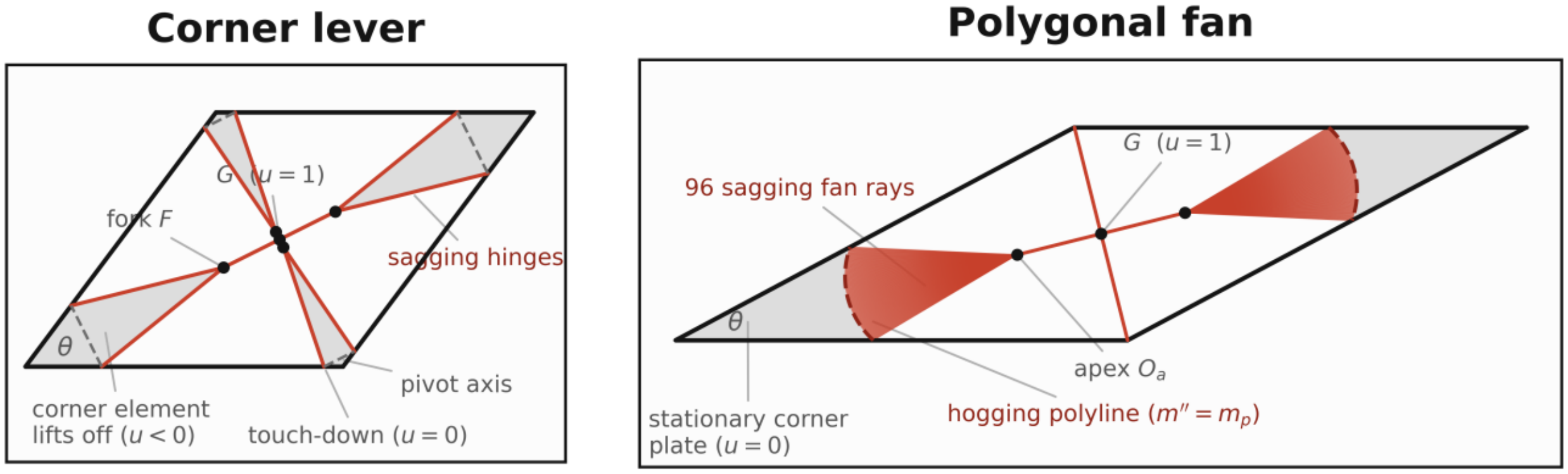

Fig. 3 Illustration of corner lever and polygonal fan mechanisms

### *5.3 The polygonalized Mansfield fan (28.07°)*

Mansfield's simply supported fan has a transcendental profile $\rho = \rho_0 sech(\alpha\varphi)$ and exists only at the acute corners (his transversality condition forces $\lambda < 45°$). We convert it into an exact mechanism, in which at each acute corner, the two touch-down points on the adjacent edges are joined by a hogging polyline of $M$ interior vertices. The corner plate between the polyline and the corner remains stationary ($u = 0$), and the fan leaves radiate from an apex on the acute diagonal to consecutive polyline vertices (sagging rays). The construction is mirrored at $G$, and the rest of the rhombus is spanned by the compatible piecewise-affine field solved from connectivity as in Section 5.1.

Each computed member ($M = 12, 24, 48, 96$) lies strictly above Mansfield's smooth infimum $k_\infty = 84.9466181$ from above; for the float-optimized geometries, the excesses over the infimum are

$$k_M - k_\infty = 9.77 \times 10^{-3}(M = 12) \rightarrow 2.64 \times 10^{-3}(24) \rightarrow 6.88 \times 10^{-4}(48) \rightarrow 1.76 \times 10^{-4}(96) \qquad (9)$$

with empirical convergence orders of 1.89, 1.94, and 1.97 (see Fig. 4), which are consistent with $O(1/M^2)$ behavior, though not an asymptotic proof (noting that no computed member ($M = 12, 24, 48, 96$) attained the smooth infimum). The certified bracket is the rationalized exact witness 84.9468341, which lies $2.16 \times 10^{-4}$ above the infimum by construction. In unarchived numerical experiments, freeing the polyline placement at $M = 12$ returns the sech profile, consistent with Mansfield's Euler–Lagrange optimality.

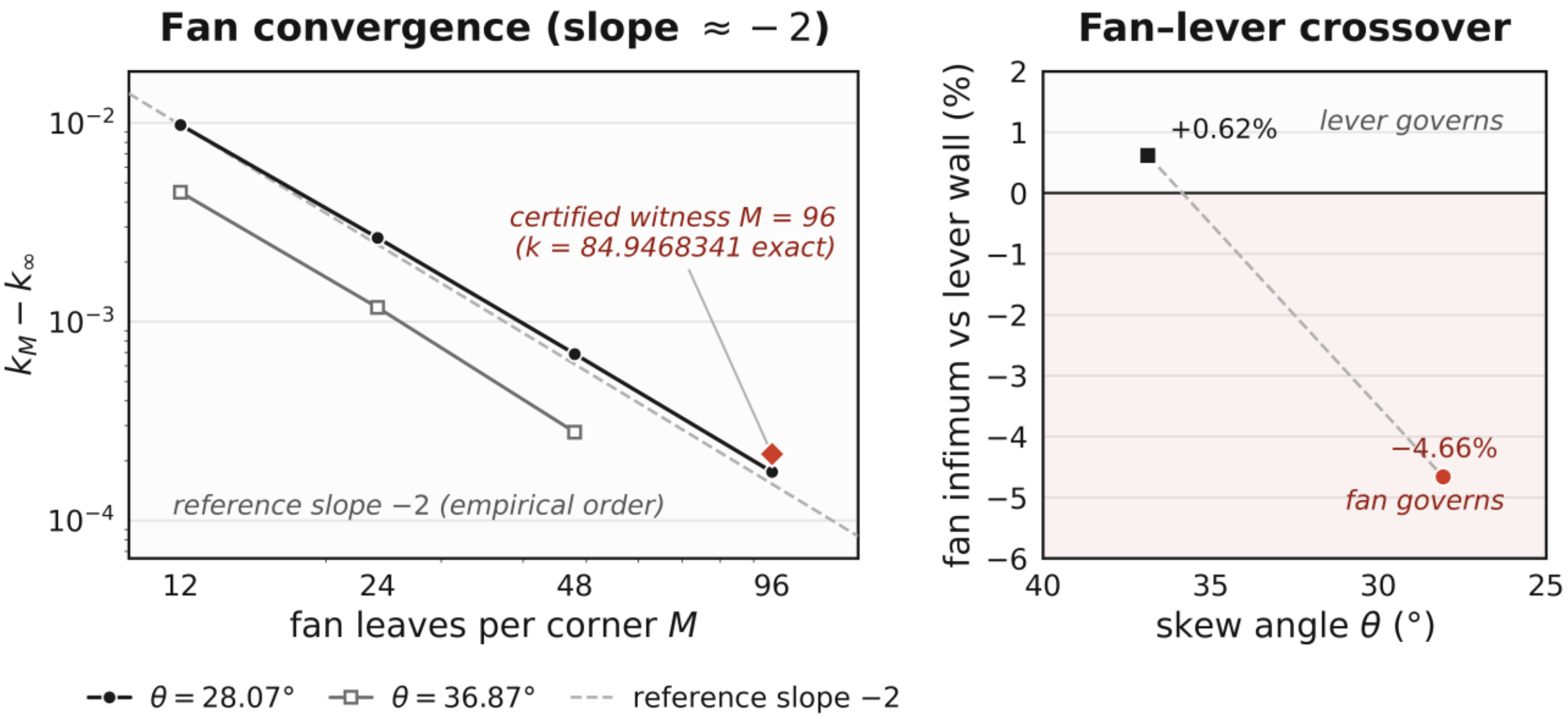

Fig. 4 Fan convergence and Fan-lever crossover

<u>Mechanism of record:</u> $k = 84.9468341$, exactly rational ($M = 96$, vertex denominators $\leq 10^5$, corner-plate rotation $\varphi = 0$; the full fraction and all vertices are archived with the mechanism file). It charges hogging along the polyline and hence requires $m' = m$; the lever mechanism $k$ = 3,561,106,875 / 39,968,062 = 89.09881… remains the best all-sagging, $m'$-independent bracket at 28.07°. Since $u \geq 0$ everywhere, the fan mechanism is valid for both the bilateral and lift-off problems.

### *5.4 Two structural dead ends*

<u>Proposition (lift-off does not pay on the fan branch).</u> For the deployed $M = 96$ fan mechanism, let $\varphi \geq 0$ be a rigid rotation of the corner plate about its touch-down chord (lifting the corner). Then $dk/d\varphi > 0$ at $\varphi = 0$: lifting the corner plate lowers the external work and increases every polyline fold, so

$$dk/d\varphi = (D'E - DE')/E^2 > 0 \; at \; \varphi = 0. \tag{10}$$

Hence, $\varphi = 0$ is a strict local minimizer of the fan branch. For the deployed $M = 96$ mechanism of record, $D$ and $E$ are piecewise-affine in $\varphi$ over the full admissible lift interval (with one fold-sign transition), and exact evaluation gives $dk/d\varphi > 0$ throughout that interval (including across its one fold-sign transition), so lift-off does not pay anywhere on the branch for the deployed witness.

So, the lever is not a perturbation of the fan, but the opposite branch of the family (i.e., the fan collapsed to a single coplanar, fold-free leaf), and the best deposited upper wall is the pointwise minimum of the two witness families, *min(fan branch, lever branch)*. The fan wins at 28.07° (exact fan bracket 84.94683 < exact lever bracket 89.09881), and at 36.87° the lever stands against the multistart fan search (best fan-branch value found 56.5176, +0.62% above the exact lever bracket 56.17071). So, the crossover lies between 36.87° and 28.07°: the 28.07° side is certified, the 36.87° side is numerical evidence (Fig. 4, right panel).

## 6.0 Lower bounds: exact equilibrium fields

The section presents our examination of the lower bounds.

### *6.1 Static admissibility and the Nielsen and Hoang criterion*

By the lower-bound theorem, any moment field $(m_{xx}, m_{\gamma\gamma}, m_{x\gamma})$ that satisfies the equilibrium equation:

$$\partial^2 m_{xx}/\partial x^2 + 2\partial^2 m_{x\gamma}/\partial x \partial y + \partial^2 m_{\gamma\gamma}/\partial y^2 = -w \tag{11}$$

respects the boundary conditions, and nowhere violates the yield criterion, certifies $w \leq w_c$ [5]. On a simply supported edge with unit normal $n$, the normal moment $m_n$ (from Section 4.1) must vanish, $m_n = 0$; a field violating this equilibrates an unprescribed boundary couple (a rotational restraint the simple support cannot supply) and certifies nothing for the simply supported problem. The square criterion $-m' \leq m_n \leq m$ for all directions is equivalent to Nielsen and Hoang's [5] six algebraic inequalities:

$$m_{xx} \leq m, m_{\gamma\gamma} \leq m, (m - m_{xx})(m - m_{\gamma\gamma}) \geq {m_{x\gamma}}^2, m_{xx} \geq -m', m_{\gamma\gamma} \geq -m', (m' + m_{xx})(m' + m_{\gamma\gamma}) \geq {m_{x\gamma}}^2 \tag{12}$$

All six are checked in exact arithmetic over the whole rhombus. For a field linear in the load, with unit-load moments $(m_{xx(1)}, m_{\gamma\gamma(1)}, m_{x\gamma(1)})$, the certified load is the largest $w$ for which all six inequalities hold; the four direct-moment caps are linear in $w$, while the two determinant caps are quadratic and are where torsion enters.

It is worth pointing out that the unilateral problem carries one further static condition that Eqs. 11–12 do not encode. Because the effective (Kirchhoff) boundary traction $V_n = n \cdot (\nabla \cdot M) + \partial m_{nt}/\partial t$, together with any concentrated corner force generated by a jump in $m_{nt}$, must be supplied by a support that can only push. Writing $r = -V_n$for the distributed reaction under the outward normal $n$ (a sign convention calibrated on the Hillerborg anchor, for which $r = 1/4$ on every edge and the edge integral recovers the total load), unilateral admissibility requires $r \geq 0$ along every edge and a nonnegative upward corner force at every corner. In a way, a field that violates either condition implicitly recruits hold-down that the unanchored slab cannot supply, and it therefore certifies only the bilateral problem

### *6.2 Oblique coordinates and the base equilibrium family*

Map the rhombus to the unit square by the oblique coordinates:

$$\xi = x - (c/s)y, \eta = y/s, (\xi, \eta) \in [0,1]^2, \tag{13}$$

so the edges $AB$, $CD$ are $\eta = 0, 1$ and $DA$, $BC$ are $\xi = 0, 1$. On $AB$ and $CD$, the normal is $(0, \pm 1)$ and $m_n = m_{\gamma\gamma}$; on the slanted edges, the unit normal is $\pm(s, -c)$ and

$$m_n = s^2 m_{xx} - 2scm_{x\gamma} + c^2 m_{\gamma\gamma} =: Q \tag{14}$$

The simply supported boundary condition on all four edges is enforced exactly, for any coefficients, by the factor structure:

$$m_{\gamma\gamma} = Ay(y - s), Q = K\xi(\xi - 1), m_{x\gamma} = t_1\eta(1 - \eta), \tag{15}$$

with $m_{xx}$ recovered from the definition of $Q$. Substituting into the equilibrium equation with $w = 1$ (note $m_{x\gamma}$ has no x-dependence, so $m_{x\gamma,x\gamma} = 0$) collapses the equilibrium equation to $2K/s^2 + 2A = -1$, i.e.

$$K = -s^2(1 + 2A)/2, \tag{16}$$

leaving a two-parameter family ($A$, $t_1$). At $c = 0$, $t_1 = 0$, $A = -1/4$, this recovers Hillerborg's square field $m_{xx} = x(1 - x)/4, m_{\gamma\gamma} = y(1 - y)/4$ [7], whose peak 1/16 certifies $w_{LB} = 16$ for the square — the anchor of the family. For $t_1 = 0$ the two governing sagging peaks admit closed forms, $max\ m_{xx(1)} = (1 + 2A)/8$ at the midpoints of AB and CD and max $m_{\gamma\gamma(1)} = -As^2/4$ along $y = s/2$, so balancing them (writing $q = max(c, s)$, since for $c > s$ the hogging cap on $m_{xx}$ takes over with $c$ in place of $s$) yields the family optimum $A^* = -1/(2(1 + q^2))$ with $w_{LB} = 8(1 + q^2)/q^2$, a formula that recovers Hillerborg's $A = -1/4$ and $w_{LB} = 16$ at $c = 0$.

At 53.13° this gives $A^* = -25/82$ with both peaks equal to 2/41 exactly and the hogging cap at 9/328 nonbinding, which certifies $w_{LB} = 41/2$. Since the tied peaks sit on edge midpoints and not in the interior, they can be flattened by enrichment, which is exactly why the family can be improved. At the strongly skew angles, the $A^*$ field fails the reaction gate of Section 6.5 on the slanted edges, so these simple family members are bilateral witnesses there. At the mild-skew angles (90°, 73.74°, 71.08°, 67.38°), the $A^*$ field also passes the reaction gate and is a unilateral witness.

### 6.3 The enriched central-symmetric field

The rhombus under uniform load is invariant under the point symmetry about $G$, i.e., under $(u, v) \rightarrow (-u, -v)$ with

$$u = \xi - 1/2, v = \eta - 1/2. \tag{17}$$

We enrich the field with central-symmetric quadratics while keeping the edge factor structure of Section 6.2 (so $m_n = 0$ stays exact on all four edges for any coefficients), and set $m_{x\gamma} = 0$ (torsion-free):

$$m_{\gamma\gamma} = \eta(\eta - 1)P(u, v), Q = \xi(\xi - 1)R(u, v), m_{xx} = (Q - c^2 m_{\gamma\gamma})/s^2, \tag{18}$$

with even quadratics

$$P = p_0 + p_1u^2 + p_2uv + p_3v^2, R = r_0 + r_1u^2 + r_2uv + r_3v^2. \tag{19}$$

Substituting into the equilibrium equation with $w = 1$ and matching polynomial coefficients pin the four $p_i$ as (affine) functions of the $r_i$, and the solution is obtained symbolically for general ($c$, $s$); the four $r_i$ remain free. Because the moments are linear in the coefficients, minimizing the peak moment over the rhombus (a Chebyshev min-max, whose optimum equals $1/w_{LB}$) is a semi-infinite LP; its dense-grid discretization is a finite LP. Then, the pipeline solves the LP on a dense grid, rationalizes the optimum to small denominators, and then certifies the rational field exactly.

For a torsion-free field, the two determinant caps in Nielsen and Hoang's [5] six inequalities are implied by the four linear caps, so with $m = m' = 1$,

$$w_{LB} = [max\ over\ \bar{\Omega}\ of\ max(m_{\mathrm{xx}}{}^{(1)}, m_{\gamma\gamma}{}^{(1)}, -m_{\mathrm{xx}}{}^{(1)}, -m_{\gamma\gamma}{}^{(1)})]^{-1}. \tag{20}$$

Two coefficient vectors are reported at the anchor angle of 53.13°. The enriched bilateral field of record is

$$(r_0, r_1, r_2, r_3) = (-19/125, -11/500, 599/1000, 399/1000), \tag{21}$$

certifying $w_{LB}$ = 26.06060…, a +27.12% improvement over the simple family's exact optimum of 41/2; this field fails the reaction gate of Section 6.5 and is a bilateral witness only. The reaction-gated unilateral field of record, deployed in Table 1, is

$$(r_0, r_1, r_2, r_3) = (-69/400, -1/500, -169/1000, 107/400), \tag{22}$$

certifying $wLB$ = 23.16161…, an exact algebraic value whose defining polynomial is archived. The same pipeline is run at all eight angles (see Table 1); each angle's deployed coefficient vector and exact (rational or algebraic) $w_{LB}$ are archived under both support models (as an example, at 71.08°, the certified unilateral load is the exact algebraic 17.88488…). The enrichment relocates the governing peaks away from the edge-midpoint ties of the simple family, and the certifier of Section 6.4 locates them without any boundary-only or grid-based assumption.

## *6.4 Exact certification of the extrema*

The extrema in this expression determine the certified lower bound. If any peak is missed, the certified value is too high (e.g., the bound becomes unconservative). Thus, the certifier enumerates all interior stationary points of each moment component by eliminating the two partial derivatives, a procedure that is complete whenever the resultants do not vanish identically, and the leading coefficients do not degenerate, with the fail-closed rule of Section 3 halting the pipeline on either event. So, the resulting stationary points, and hence the certified loads, are algebraic numbers over the rational coefficient field. Edge restrictions are treated as univariate problems, and the four vertices are checked directly.

The binding cap of the deployed fields is a tangency with the governing direct-moment component ($m_{xx(1)}$ at 90°, 53.13°, and 36.87°; $m_{\gamma\gamma(1)}$ at the other five angles) attains $1/w_{LB}$ exactly. An independent, standalone proof reduces the critical point of the binding component to a univariate real-root problem and proves the tangency symbolically; the non-binding caps clear with a strictly positive margin at every angle, with the per-angle margins archived. At five of the eight angles (73.74°, 53.13°, 46.40°, 36.87°, and 28.07°), the governing maximum sits at an interior critical point above its boundary values — a peak a boundary-only or grid-based argument would miss; at 90°, 71.08°, and 67.38°, it is attained on an edge, where the exact univariate edge extremization certifies it. For the unilateral certificates, the same discipline covers the reaction condition of Section 6.1, wherein each edge restriction of $r$ is a univariate polynomial with rational coefficients, its sign is certified by exact root isolation, and the corner jumps in $m_{nt}$ are computed and verified to vanish.

## *6.5 Unilateral admissibility: the reaction gate*

The fields in Sections 6.2–6.4 satisfy the equilibrium equations, the boundary condition $m_n = 0$, and the yield criterion, thereby certifying the solution of the bilateral problem. But, the unilateral problem additionally requires the one-signed reactions of Section 6.1, and the ansatz makes this condition structurally simple to certify. This is because both edge factors in Eq. (18) vanish at every vertex, the moment tensor is identically zero at the four corners for any coefficient vector, so every corner jump in $m_{nt}$ vanishes, and only the distributed edge reactions require verification. With $m_{x\gamma} = 0$, the twist in edge coordinates reduces to $m_{nt} = (c/s)(Q - m_{\gamma\gamma})$ on the slanted edges and vanishes on $AB$ and $CD$, so each edge restriction of r is a polynomial whose coefficients are linear in the free coefficients (on $AB$, $r = -P(u, -1/2)/s$; on $BC, r = -(1/s)R(1/2, v) + (2c/s)[2vP(1/2, v) + (v^2 - 1/4)P_v(1/2, v)]$; opposite edges follow by central symmetry).

The bilateral fields of record fail this gate at every skew angle except 90°—the Hillerborg square field has a reaction of 1/4 on every edge and passes, as noted below; take the case of 53.13°. In this case, the reaction on $BC$ changes sign along the edge, from $r = +281923/800000$ at $\eta = 1/4$ to $r = -0.2800$ at $\eta = 0.9$, so the field demands hold-down over a finite region adjacent to the acute corner and serves as the gate's negative control in the sense of Section 3. As one can see, the statics and the kinematics identify the same corner physics, since the hold-down demand concentrates precisely where the lever mechanisms of Section 5.2 lift. Appending $r \geq 0$ on each edge to the linear program of Section 6.3 (the restrictions are linear in the coefficients, so the problem remains an LP) and certifying every rationalized field exactly yields the unilateral brackets of Table 1, whose binding margins are small but strictly positive (the smallest certified reaction minimum is $1.21 \times 10^{-5}$, at 67.38°), and which reduce to Hillerborg's field at 90°, where $r = 1/4$ and the gate passes unmodified. At 28.07°, the degree-2 family cannot remain tight under the reaction constraint, and raising the enrichment to even quartics in $P$ and $R$ (same edge-factor structure, $m_{x\gamma} = 0$, nine free coefficients) restores the bracket to the exact 53,453,440,000/906,718,567 = 58.95263, which exceeds the old bilateral value of 54.07211. This means that this is the best certified field found for both support models at that angle.

### *6.6 Degree sweep, torsion, and open cases*

A degree sweep (LP[2] on a grid) of the bilateral problem shows the best achieved torsion-free value at 53.13°, rising slowly from 26.1 at degree 6 to 27.9 at degree 10, well short of the upper bracket 33.036 (the degree-6 through degree-10 sweep values are reported from our working notes). Building on how each sweep value is a feasible member (and not a bound on the class), the sweep cannot establish a ceiling for torsion-free fields. The slow growth is consistent with much of the residual bilateral gap being carried by the missing torsion. It is worth noting that we do not claim the polynomial degree is exhausted. In fact, we later show that a degree-4 sweep tightens the certified lower bracket at every angle. This may imply that the use of higher polynomials can be of merit. Noting how torsion fields require the degree-8 determinant caps of Nielsen and Hoang's [5] six inequalities to be extremized exactly, and the hardening of that path is left as future work.

The bottom-steel-only case $m' = 0$ remains open for skew with every member of the ansatz certifying 0. On a slanted edge, $m_n = 0$, together with the one-sided criterion, forces the moment tensor toward a rank-one state aligned with that edge. At the acute corner, the two adjacent edges demand rank-one states aligned with nonparallel directions, forcing $M = 0$ at the corner itself, and the present ansatz cannot remain positive semidefinite in its neighborhood. This is an ansatz limitation, not a slab property — the square certifies $w_{LB} = 16$ with $m' = 0$.

[2] Minimizing the peak moment over the field coefficients, which is a linear program (LP) because the moments are linear in the coefficients.

## 7.0 Results

This section reports on the family bracket, comparisons against published data, and the corner-condition ladder.

### 7.1 The family bracket

Table 1 shows the certified family bracket, where the upper brackets $k_{UB}$ are exact rationals, and each lower bracket $w_{LB}$ is exact — rational or, where the governing extremum is an algebraic number, an exact algebraic value — shown to 5 decimals ($k_{UB}$ fractions in Table 2). Further, $k_X$ is the exact no-lever diagonal-X value $24/sin^2\theta$. The lever gain is $k_X/k_{lever} - 1$, computed against the $m'$-independent all-sagging lever bracket at every angle (counted against the retained fan $k_{UB}$ at 28.07°, which requires $m' = m$, the gain rises to +27.6%).

Table 1 The certified family bracket.

| $\theta$ | $(c, s)$ | $w_{LB}$ | $k_{UB}$ | $ratio$ | $k_X(exact)$ | $gain$ |
|---|---|---|---|---|---|---|
| 90.00° | (0, 1) | 16.00000 | 22.18579 | 1.387 | 24 | +8.2% |
| 73.74° | (7/25, 24/25) | 17.46438 | 23.83933 | 1.365 | 625/24 | +9.2% |
| 71.08° | (12/37, 35/37) | 17.88488 | 24.47788 | 1.369 | 32856/1225 | +9.6% |
| 67.38° | (5/13, 12/13) | 18.60130 | 25.55418 | 1.374 | 169/6 | +10.2% |
| 53.13° | (3/5, 4/5) | 23.16161 | 33.03605 | 1.426 | 75/2 | +13.5% |
| 46.40° | (20/29, 21/29) | 27.14358 | 39.61614 | 1.460 | 6728/147 | +15.5% |
| 36.87° | (4/5, 3/5) | 37.01673 | 56.17071 | 1.517 | 200/3 | +18.7% |
| 28.07° | (15/17, 8/17) | 58.95263 | 84.94683 | 1.441 | 867/8 | +27.6%* |

*Note.* Lower brackets are certified unilateral (compression-reaction) bounds and are a fortiori valid bilateral bounds; the 28.07° row uses a degree-4 enriched field (all others degree-2), superseding the former bilateral value 54.07211 at that angle. The 90° lower bracket is the exact Hillerborg field. The 28.07° upper bracket is the fan mechanism (requires $m' = m$); the best all-sagging bracket there is the lever at 89.09881°. *fan-based; the $m'$-independent lever gain here is +21.6%.

Table 2 Exact rational values of the upper brackets in Table 1 (the 28.07° fan value is a 508-digit-numerator rational, deposited in the reproducibility archive and shown here in decimal form)

| $\theta$ | $k_{UB}\ (exact)$ | $decimal$ |
|---|---|---|
| 90.00° | 4,100,000 / 184,803 | 22.18579... |
| 73.74° | 3,943,656,250 / 165,426,447 | 23.83933... |
| 71.08° | 500,942,112 / 20,465,095 | 24.47788... |
| 67.38° | 3,033,940,000 / 118,725,777 | 25.55418... |
| 53.13° | 169,250,000 / 5,123,191 | 33.03605... |
| 46.40° | 856,478,750 / 21,619,437 | 39.61614... |
| 36.87° | 603,550,000 / 10,744,923 | 56.17071... |
| 28.07° | fan mechanism, exact rational (archived) | 84.9468341 |
| | lever bracket 3,561,106,875 / 39,968,062 | 89.09881... |

Theorem (certified family bracket). For each row ($\theta; c, s$) of Table 1, the collapse coefficient $k_c = w_c L^2/m$ of the simply supported (unilateral, lift-off) unit rhombus under the square yield criterion with $m' = m$ satisfies:

$$w_{LB}(\theta) \leq k_c(\theta) \leq k_{UB}(\theta) \tag{23}$$

where $w_{LB}(\theta)$ is the exact certified load of Section 6 and $k_{UB}(\theta)$ is the exact mechanism witnessed in Section 5. The bracket family is drawn in Fig. 5a; the corner-demand chart in Fig. 5b.

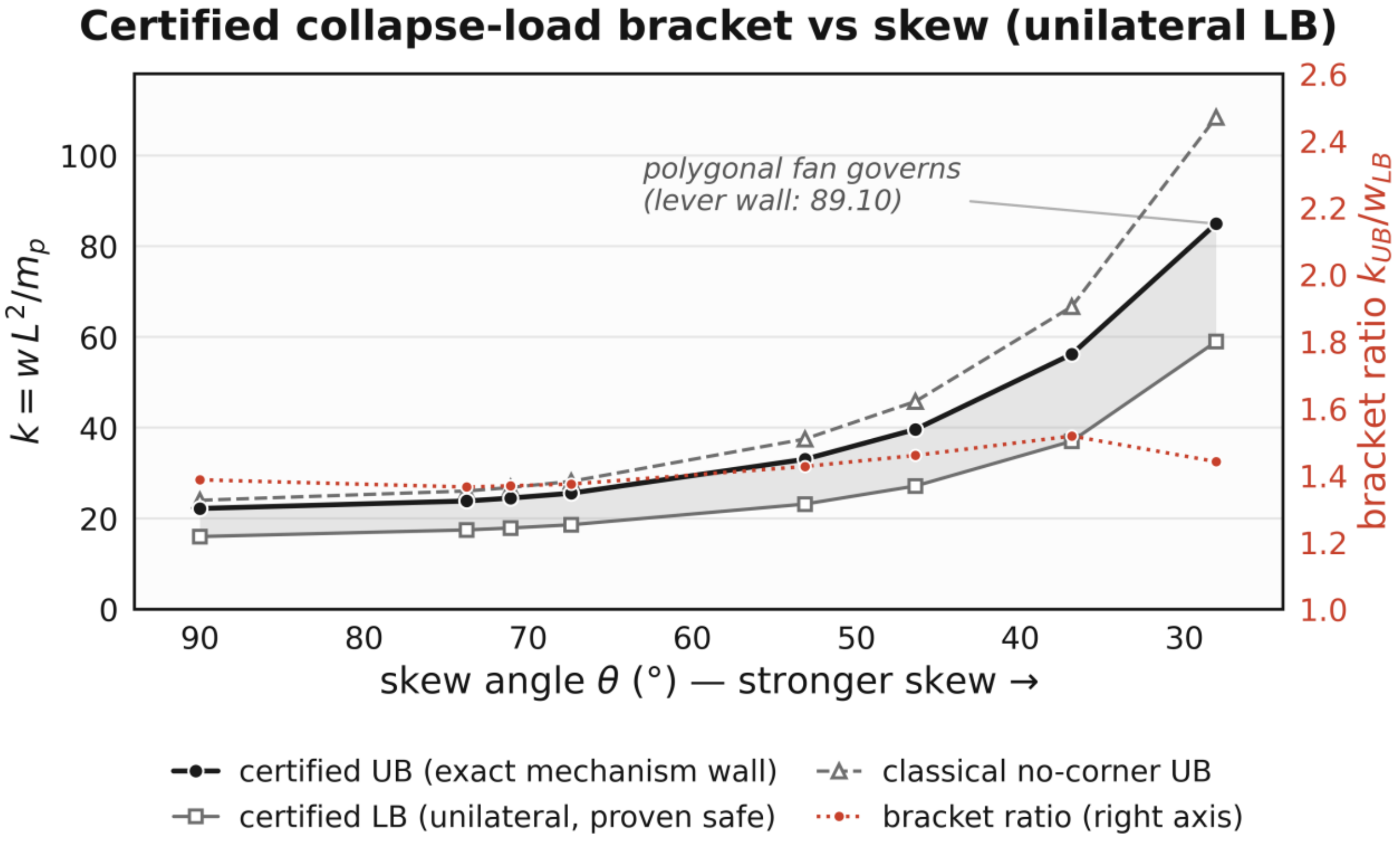

(a) Certified collapse-load bracket and skew

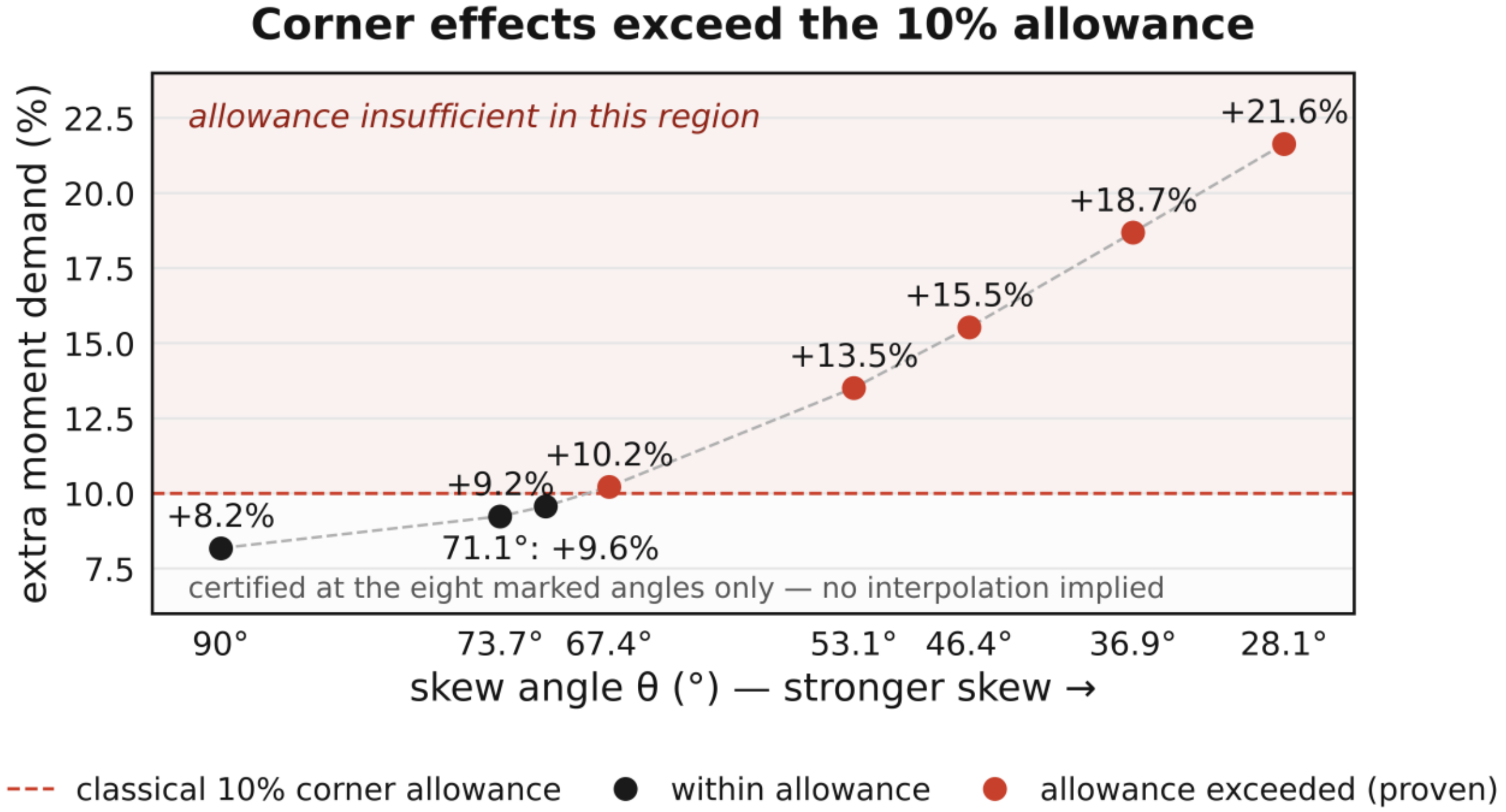

(b) Effect of corners

Fig. 5 Additional results

The lever gain is monotone in skew, driven by the acute corner, with exact gains (to four decimals) of 8.1774% < 9.2382% < 9.5733% < 10.2233% < 13.5124% < 15.5304% < 18.6858% < 21.6346% from 90° to 28.07°. The traditional 10% corner allowance [9] is exceeded, with certified exceedance for $\theta \leq 67.38°$ (+10.2%). The best-found mechanism at 71.08° remains within (+9.6%), though this side is not certified, and the exceedance roughly doubles by 28°. As both sides of each comparison are upper bounds on the same problem, this statement needs no lower bound. The monotonicity is structurally expected and reflects how, as the acute angle sharpens, the corner element's lever arm grows relative to the slab area while the edge regions that resist the collapse load shrink, concentrating the collapse demand into a geometry that the no-lever diagonal-X mechanism cannot represent. The practical consequence is that the 10% allowance, calibrated (at best) to the square, is certified to be exceeded at 67.38° and at every certified stronger skew, with the required correction ranging from 8.2% to 21.6% across the eight certified angles.

As one can see, the certified bracket is two-sided at every angle, with ratios ranging from 1.365 (at 73.74°) to 1.517 (at 36.87°). These ratios reflect the deployed enrichment via degree-2 at every angle except the degree-4 field at 28.07°. That exception is forced by the unilateral reaction gate, in which at 28.07°, the degree-2 field is too rigid to satisfy $r \geq 0$ on all four edges without sacrificing the certified floor (e.g., the best degree-2 field found certifies only 38.11). Thus, widening the bracket ratio to 2.23. Raising the same torsion-free family to even quartics restores the certified floor to the exact 58.95263 and the bracket to 1.441. Thus, as we noted earlier, they are not the tightest attainable because higher-degree enrichment further tightens the lower bracket at every angle, as the degree-4 sweep below shows.

In an effort to examine the above, the same propose–certify pipeline was rerun at every angle with the field enriched to even quartics in $P$ and $R$ (nine free coefficients, the same edge-factor structure, torsion-free, and the same reaction gate of Section 6.5). Every enriched field certifies exactly and passes the reaction gate, so Table 3 reports certified *unilateral* lower brackets throughout. We note that degree-4 raises the certified lower bound at every angle that admits improvement, by a certified +1.22% to +9.79% across 73.74°–36.87°, and correspondingly narrows the bracket ratio (for example, from 1.426 to 1.299 at 53.13°, and the family means from 1.417 to a certified 1.362). Further, the same table shows that the two boundary rows behave as expected, wherein at 90°, the degree-2 field is already the exact Hillerborg solution (enrichment yields nothing), while 28.07° already carries a degree-4 field in Table 1.

Table 3 The certified family bracket (degree-4).

| $\theta$ | $(c, s)$ | $w_{LB}$ | $k_{UB}$ | $ratio$ | $w_{LB}$ *(degree-2)* | $gain\ vs\ degree-2$ |
|---|---|---|---|---|---|---|
| 90.00° | (0, 1) | 16.00000 | 22.18579 | 1.387 | 16.00000 | +0.00% |
| 73.74° | (7/25, 24/25) | 17.67686 | 23.83933 | 1.349 | 17.46438 | +1.22% |
| 71.08° | (12/37, 35/37) | 18.28372 | 24.47788 | 1.339 | 17.88488 | +2.23% |
| 67.38° | (5/13, 12/13) | 19.29749 | 25.55418 | 1.324 | 18.60130 | +3.74% |
| 53.13° | (3/5, 4/5) | 25.42814 | 33.03605 | 1.299 | 23.16161 | +9.79% |
| 46.40° | (20/29, 21/29) | 29.79084 | 39.61614 | 1.330 | 27.14358 | +9.75% |
| 36.87° | (4/5, 3/5) | 39.27369 | 56.17071 | 1.430 | 37.01673 | +6.10% |
| 28.07° | (15/17, 8/17) | 58.95263 | 84.94683 | 1.441 | 58.95263 | +0.00% |

We stress that the point of presenting the above table is not that degree-4 is the “correct” degree—higher enrichment would tighten the bound further still, since subdivision refines the certified floor of a fixed field and, the families being nested, the best attainable certified floor is nondecreasing in degree (the deposited per-degree values are best-found search results, not certified family optima—but that the certified two-sided bracket, the exact unilateral certification, and the human–AI construction that produces them are independent of the degree. So, raising the degree monotonically narrows the bracket without loss of rigor or change to the method or its guarantees. This also means that Table 1 is reported as the deployed baseline, and the residual gap it leaves is conjectured, not proved, to reflect the enrichment budget rather than a limit of the approach.

## 7.2 Head-to-head with Mansfield's fan family

Mansfield's [12] family was reimplemented from his equations. His clamped square evaluates to 10.720 (he reports 10.723, but Fox's [20] exact value is 10.7128), and the simply supported square degenerates to exactly 24. Both columns of Table 4 are evaluated at the exact Pythagorean angle across $c$ (e.g., 28.0725°, not the rounded label); at the rounded angle Mansfield's optimum shifts by $1.2 \times 10^{-4}$ in $pa^2/M$ and rounds as 4.7028. It should be noted that the 28.07° gap of −0.00025% is computed from the unrounded values (exact 84.9468341 vs. smooth-family infimum 84.9466181 in $k$ units), not from the 4-decimal table entries.

Table 4 Comparison with Mansfield's fan family.

| $\theta$ | Mansfield fan UB | ours | tighter |
|---|---|---|---|
| 90.00° | 6.0000 | 5.5464 | ours −7.6% |
| 67.38° | 5.8602 | 5.4435 | ours −7.1% |
| 53.13° | 5.5955 | 5.2858 | ours −5.5% |
| 36.87° | 5.0866 | 5.0554 | ours −0.6% |
| 28.07° | 4.7029 | 4.7029 (certified) | his infimum −0.00025% (not attained) |

## 7.3 Published design coefficients are unsafe at skew

Kumar et al. [11] tabulate moment coefficients for skew slabs from optimized envelope yield-line patterns. Their Case 9 (all edges simply supported), aspect ratio 1, is our rhombus (see Table 5). The implied collapse coefficient is $k = 1/\alpha_x$, and their values reproduce the no-corner-effect diagonal-X mechanism $k = 24/\sin^2\theta$ to their rounding — the envelope pattern cannot represent corner fans or levers. Because these coefficients coincide with the no-corner value $24/\sin^2\theta$, the deficits reported below are the same corner-lever gain shown in Table 1 (see also Fig. 5b), now expressed.

Table 5 Kumar et al.'s design table vs. the certified/best upper bounds. "≥" is structural: our value is itself an upper bound, so the true deficit can only be larger. Comparison values are numerical - optimized.

| skew | corner $\theta$ | Kumar $k = 1/\alpha_x$ | $24/\sin^2\theta$ | our best UB | mechanism | moment deficit |
|---|---|---|---|---|---|---|
| 0° | 90° | 23.98 | 24.000 | 22.18579 | lever | ≥ +8.1% |
| 30° | 60° | 32.05 | 32.000 | 28.634 | lever | ≥ +11.9% |
| 45° | 45° | 48.08 | 48.000 | 41.385 | lever | ≥ +16.2% |
| 60° | 30° | 96.15 | 96.000 | 76.711 | fan | ≥ +25.3% |

The fan–lever crossover reproduces at the following intermediate angles: the lever wins at corner 45° (41.39 vs. fan 42.97), the fan at corner 30° (76.71 vs. lever 79.24) — consistent with the certified family's crossover between 36.87° and 28.07°, and 76.711 at corner 30° orders correctly below the certified 84.947 at 28.07°. This means that Kumar et al. [11] seem to underestimate the required moment at 60° skew by an estimated 25% or roughly 2.5× the traditional 10% corner allowance though this 60° figure rests on a best-found numerical mechanism; only the 0° row is exactly certified.

## *7.4 Consistency with independent von Mises FEM limit analysis*

Capsoni and Vicente da Silva [13] ran Mindlin-plate FE model kinematic limit analysis on the same Mansfield rhombic-plate family (their Table VI, simply supported row, finer mesh). Their own framing shows the square-criterion solution with a lower bound to the von Mises one, and $\times 2/\sqrt{3}$an upper bound — so their value divided by the true square-criterion coefficient must lie in $(1,2/\sqrt{3} \approx 1.1547]$. Their normalization follows Mansfield, so $k_V M = 4(pr^2/M_P)/sin^2\theta$; against our upper bounds at their five angles. Table 6 shows that all five ratios fall within the interval predicted by the criterion sandwich for the true collapse coefficients. Since both values are upper bounds, their ratio does not constitute a two-sided bracket on the true collapse load. The comparison is included because the ratios at all five angles fall within the range predicted by the criterion-scaling inequality, which we report as a consistency check rather than an independent corroboration, since the ratio of two upper bounds does not bound the true collapse coefficient.

Table 6 Consistency with Capsoni and Vicente da Silva [13]

| corner $\theta$ | Capsoni $pr^2/M_P$ | $k_{VM}$ | our UB (square crit.) | ratio | in (1, 1.1547]? |
| --- | --- | --- | --- | --- | --- |
| 90° | 6.278 | 25.112 | 22.18579 (certified) | 1.132 | yes |
| 75° | 6.197 | 26.568 | 23.581 (lever, float) | 1.127 | yes |
| 60° | 5.966 | 31.819 | 28.634 (lever, float) | 1.111 | yes |
| 45° | 5.609 | 44.872 | 41.385 (lever, float) | 1.084 | yes |
| 30° | 5.140 | 82.240 | 76.711 (fan, float) | 1.072 | yes |

## *7.5 The square corner-condition ladder*

Thavalingam's [27] automated yield-line optimization method runs the simply supported square under bilateral (held-down) corners across top-steel ratios (his Example 7, Table 6.4) — an independent LP-based audit of the classical bilateral ladder. Placing our certified value in that ladder isolates what the corner condition is worth ($k = wL^2/m$). Table 7 shows that at $m' = m$, the best-known bilateral mechanism gives 24, and our certified unilateral upper bound gives 22.18579 — the support condition alone lowers the best-known upper bound by 7.6%. It is worth stressing that this is an upper-bound vs.-upper-bound mechanism comparison. Therefore, a statement about the true collapse loads would need matching lower bounds, and both exact values remain open.

Table 7 The simply supported square corner-condition ladder.

| Corner condition | $m'/m$ | $k$ | source |
|---|---|---|---|
| bilateral | 1.0 | 24 (corner mechanisms suppressed) | classical; Thavalingam's optimizer converges to 24.0 |
| bilateral | 0.5 | 23.60 → 23.5576 (fan) | Johansen ≈23.6; Wood and Armer [28]: 23.60; LP fan 23.5576 |
| bilateral | 0.0 | 22.0 → 21.7 → 21.51 → 21.40 | Johansen lever 22.0 (LP 22.0041); circular fan 21.7; LP fan 21.5126; Mansfield [8] hyperbolic fan 21.40 |
| unilateral (lift-off) | any | 22.18579 (exact certified UB) | ours (all-sagging lever, $m'$-independent) |

### *7.6 Design aid tool*

To make the evaluation accessible for routine design, an interactive single-file tool is provided in Fig. 6. The tool takes the skew angle, span, and moment capacity as inputs and classifies the applied load into one of three zones: proven safe (the load falls below the certified lower bound), within the bracket (the load falls between the lower and upper bounds), or proven to cause collapse (the load exceeds the certified upper bound). The underlying coefficients are reproduced directly from Tables 1 and 2, so every value the tool reports carries the same exact certification as the tabulated results. A static version of the coefficient table, including worked examples in the format $m_p \geq wl^2/k_{safe}$, is archived with the paper for use without the interactive tool.

DESIGN AID

# Certified Skew-Slab Design Aid

Rhombic plan of side length $L$, all four edges simply supported with corner lift-off permitted (unilateral supports), uniform load $w$. Normalization $k = w \cdot L^2/m_p$. At each of the eight certified corner angles the true collapse coefficient is **proven** to lie in $[k_{safe}, k_{mech}]$. Certificates exist at these eight angles only — between them nothing is certified, and this page performs no interpolation. Displayed coefficients are **outward-rounded** 6-decimal values of the exact certificates (lower bounds rounded down, upper bounds rounded up), so every on-page comparison stays on the safe side of the exact value; each row's exact rational/algebraic certificate is referenced below.

**Validity condition:** isotropic reinforcement with **equal hogging and sagging capacity, $m' = m_p$** (equal top and bottom steel). Both the safe bound and the mechanism bound are certified under this yield criterion only. Do **not** use this aid for bottom-steel-only or unequal top/bottom reinforcement.

## 1 · Your slab

| side length L (m) | moment capacity $m_p = m'$ (kN·m/m) | applied load w ($kN/m^2$) — optional |
| --- | --- | --- |
| 6.0 | 45 | leave empty to skip check |

acute corner angle θ — the conventional *skew* angle is 90° − θ (shown under each button)

| θ 90.00° | θ 73.74° | θ 71.08° | θ 67.38° | **θ 53.13°** | θ 46.40° | θ 36.87° | θ 28.07° |
| --- | --- | --- | --- | --- | --- | --- | --- |
| skew 0.00° | skew 16.26° | skew 18.92° | skew 22.62° | skew 36.87° | skew 43.60° | skew 53.13° | skew 61.93° |

## 2 · Certified result

| PROVEN SAFE UP TO | COLLAPSE PROVEN AT ≥ | CLASSICAL NO-CORNER CLAIM |
| --- | --- | --- |
| **28.9520** $kN/m^2$ | **41.2951** $kN/m^2$ | **46.8750** $kN/m^2$ |
| unilateral lower bound — coefficient rounded down (safe side) | mechanism upper bound — coefficient rounded up (safe side) | lands in the proven-collapse zone |

Corner effects at θ = 53.13° (skew 36.87°) demand **+13.5%** extra moment vs the classical no-corner design — the 10% allowance is **exceeded**.

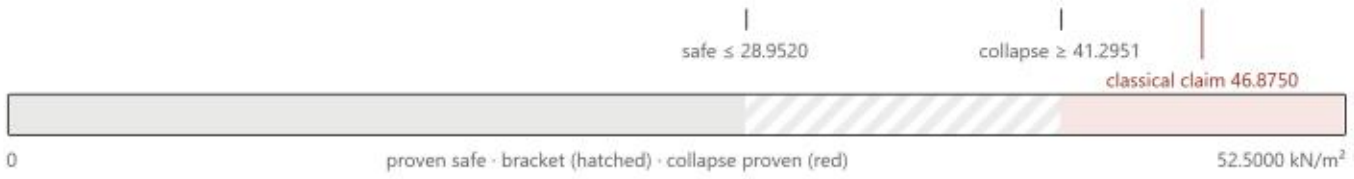

Boundary convention: a load equal to the displayed safe threshold is classified **safe**; a load equal to the displayed collapse threshold is classified **collapse proven** (both thresholds are outward-rounded, so each classification is conservative). Threshold arithmetic on this page is IEEE double precision applied to the outward-rounded coefficients; for loads within $10^{-9}$ relative of a threshold, check against the exact certificates directly.

## 3 · Corner effects vs the classical 10% allowance

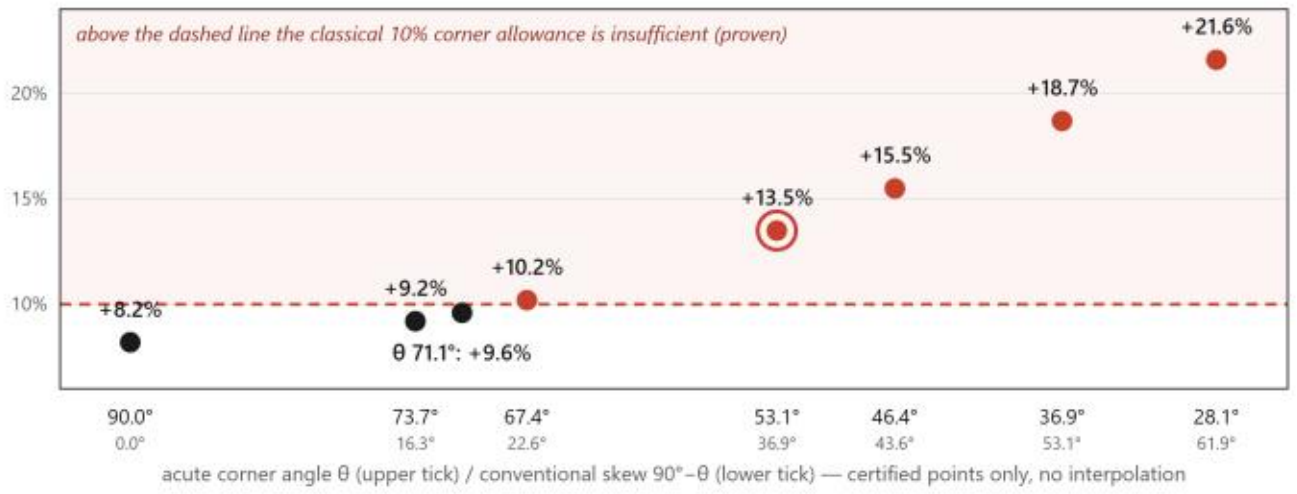

## 4 · Certified coefficient table

| θ (corner) | skew 90°−θ | corner (cos, sin) | $k_{safe}$ (LB↓) | $k_{mech}$ (UB↑) | k classical | extra demand[a] | 10% allowance |
| --- | --- | --- | --- | --- | --- | --- | --- |
| 90.00° (square) | 0.00° | (0, 1) | 16.000000 | 22.185788 (lever) | 24.000000 | +8.2% | within |
| 73.74° (7-24-25) | 16.26° | (7/25, 24/25) | 17.464378 | 23.839334 (lever) | 26.041667 | +9.2% | within |
| 71.08° (12-35-37) | 18.92° | (12/37, 35/37) | 17.884882 | 24.477879 (lever) | 26.821224 | +9.6% | within |
| 67.38° (5-12-13) | 22.62° | (5/13, 12/13) | 18.601302 | 25.554182 (lever) | 28.166667 | +10.2% | **exceeded (marginal)** |
| 53.13° (3-4-5) | 36.87° | (3/5, 4/5) | 23.161609 | 33.036052 (lever) | 37.500000 | +13.5% | **exceeded** |
| 46.40° (20-21-29) | 43.60° | (20/29, 21/29) | 27.143584 | 39.616145 (lever) | 45.768707 | +15.5% | **exceeded** |
| 36.87° (4-5-3) | 53.13° | (4/5, 3/5) | 37.016726 | 56.170715 (lever) | 66.666667 | +18.7% | **exceeded** |
| 28.07° (8-15-17) | 61.93° | (15/17, 8/17) | 58.952625 | 84.946835 (fan)[b] | 108.375000 | +21.6% | **exceeded ~2×** |

[a] Extra moment demand = $k_{classical}/k_{lever} - 1$ in exact witness arithmetic — the $m'$-independent corner-**lever** gain (all-sagging, needs no hogging capacity). Since the lever value is itself an upper bound, this is the **minimum** extra demand: where marked, the 10% allowance is exceeded by proof, not estimate.

[b] At θ = 28.07° the mechanism wall of record is the polygonal **fan** ($k_{mech}$ above), which charges hogging and therefore requires $m' = m_p$; counting it, the extra demand there rises from +21.6% to **+27.6%**. The all-sagging lever bound at that angle is 89.098813 (rounded up from 3561106875/39968062). At the other seven angles $k_{mech}$ is the exact corner-lever witness.

Design check: $m_p \ge w \cdot L^2/k_{safe}$ is proven safe (under $m' = m_p$). LB↓ / UB↑ mark the outward rounding direction at 6 decimals.

▶ **Exact certificate references (per row)**

Fig. 6 Interface of the developed design aid

# 8.0 Conclusions

This paper presents exact two-sided collapse brackets for simply supported skew slabs under the square yield criterion at eight angles from 90° to 28.07°, with bracket ratios between 1.365 and 1.517. Both bounds are exact machine-checkable for the upper bounds and exact algebraic values for the lower bounds. The certified upper bounds sit below Mansfield's fan values in an upper-bound-to-upper-bound comparison across support models (up to 7.6% at the square, where his fan degenerates to the diagonal-X value $k = 24$), and the corner-lever correction to the yield-line load is certified to exceed the traditional 10% design allowance at 67.38° and at every certified stronger skew (best-found 9.6% at 71.08°, one-sided evidence only), reaching roughly twice the allowance at strong skew. This implies that these margins are large enough to warrant re-examination of the corner-moment provisions in reinforced-concrete codes. The human–AI agent framework demonstrated here can be extended to other problems in structural mechanics where candidates can be proposed numerically and certified exactly, and the natural next targets include shakedown and ratcheting enclosures under moving loads. Additional findings include:

- Exact two-sided collapse brackets are reported for eight skew angles from 90° to 28.07°, with bracket ratios ranging from 1.365 (at 73.74°) to 1.517 (at 36.87°). To our knowledge, no published work reports such brackets for a genuinely skew slab under the square yield criterion, or treats the unilateral (lift-off) corner condition at skew geometry; we found none in the literature surveyed.

- The corner-lever correction to the no-lever yield-line load grows monotonically from +8.2% at 90° to +21.6% at 28.07°.

- Published design coefficients for skew slabs can underestimate the required moment capacity by at least 8.1% at 0° skew (exactly certified) and by an estimated 11.9% at 30°, 16.2% at 45°, and 25.3% at 60° (best-found numerical mechanisms); the 0° deficit is bounded from below because its comparison value is itself a certified upper bound.

- For the deployed $M = 96$ fan witness, lifting the corner plate increases the collapse coefficient, so $\varphi = 0$ is a strict local minimizer, verified exactly over the full lift interval.

- At the square, the certified unilateral (lift-off) upper bound of 22.186 is 7.6% below the bilateral (held-down) value of 24; the support condition alone accounts for this difference.

## Data availability

Data is available on request from the author.

## Conflict of interest

The author declares no conflict of interest.

## Funding declaration

None.